\documentclass[conference]{IEEEtran}
\IEEEoverridecommandlockouts
\usepackage{amsmath,amssymb,amsfonts,amsthm}
\usepackage{algorithmic}
\usepackage{graphicx}
\usepackage{textcomp}
\usepackage{xcolor}
\usepackage{bbold}
\usepackage{multirow}
\usepackage{balance}

\usepackage{afterpage}

\usepackage{float}
\floatstyle{plaintop}
\restylefloat{table}

\usepackage{booktabs}
\usepackage{subcaption}
\usepackage{makecell}

\usepackage{hyperref}

\newtheorem{example}{Example}

\usepackage{siunitx}

\usepackage{svg}
\usepackage{subcaption}
\usepackage{comment}
\usepackage{listings}

\usepackage[
	backend=biber,
	citestyle=ieee-comp,
    bibstyle=ieee, 
	sortcites=true,
	url=true,
	eprint=true,
	giveninits=false,
	minnames=1,
	maxnames=3
	]{biblatex}
\usepackage{csquotes}

\AtEveryBibitem{%
	\clearname{editor}%
	\clearfield{series}%
	\clearfield{isbn}%
	\clearfield{issn}%
	\clearfield{day}%
	\clearfield{month}%
	\clearfield{place}%
	\clearlist{location}%
	\clearfield{eventtitle}%
	\ifentrytype{inproceedings}{%
		\clearlist{publisher}
	}{}%
    \ifentrytype{software}{%
    }{%
        \ifentrytype{online}{%
        }{%
            \clearfield{url}%
            \clearfield{urlyear}%
        }%
    }%
}
\renewcommand{\baselinestretch}{.963}

\def\BibTeX{{\rm B\kern-.05em{\sc i\kern-.025em b}\kern-.08em
    T\kern-.1667em\lower.7ex\hbox{E}\kern-.125emX}}

\usepackage{tikz}
\usetikzlibrary{decorations.pathreplacing}  %
\usetikzlibrary{quantikz}
    
\begin{document}

\title{Leveraging Flexible Auxiliary Qubit Placement\\ for Lattice Surgery Compilation on Color Codes}

\author{
\IEEEauthorblockN{Hsuan-Chu Chen\textsuperscript{1,}\IEEEauthorrefmark{1},
Laura S. Herzog\textsuperscript{1,}\IEEEauthorrefmark{1}\textsuperscript{,}\IEEEauthorrefmark{2},
Robert Wille\textsuperscript{1,2}}
\IEEEauthorblockA{\textsuperscript{1}Chair for Design Automation, Technical University of Munich, Germany}
\IEEEauthorblockA{\textsuperscript{2}MQSC, Garching near Munich, Germany}
\thanks{\IEEEauthorrefmark{1}These authors contributed equally to this work.}
\thanks{\IEEEauthorrefmark{2}Corresponding author: laura.herzog@tum.de}
}
\maketitle
\begin{abstract}
Topological quantum error correcting codes are among the leading candidates for fault-tolerant large-scale quantum computation. Lattice surgery has emerged as a core paradigm for performing logical operations on two-dimensional architectures with nearest-neighbor connectivity using topological codes in general. Yet compilation efforts in this context have so far focused almost exclusively on the surface code. The color code, however, offers advantages over the surface code in this setting -- in particular, the more flexible structure of its logical operators and the availability of transversal single-qubit Clifford gates. Yet color code compilation remains largely underexplored. In this work, we utilize the flexibility to move logical qubits during the measurement-based execution of the CNOT gate, applied to color codes. While this offers substantial potential, existing compilers utilize this degree of freedom just in a ``coarse-grained'' fashion, i.e., they do not explicitly specify the position of the auxiliary qubit during CNOT execution, effectively treating the entire path as blocked throughout as a simplifying assumption. %
Here, we leverage this flexibility: by separating the two phases of the lattice surgery CNOT, many crossing paths can be routed in parallel by a suitable choice of auxiliary qubit positions. This ``fine-grained'' routing applies directly to static logical qubit allocations, where control and target qubits remain fixed, and the auxiliary qubit is chosen somewhere along the shortest available path. Furthermore, the flexibility to place the auxiliary qubit can naturally be extended beyond the path itself, leading to the exploitation of movable logical qubits. Evaluations demonstrate that the ``fine-grained'' approach substantially reduces routed circuit depth compared to both the static and dynamic ``coarse-grained'' compilation schemes.  %
\end{abstract}

\begin{IEEEkeywords}
quantum error correction, color code, lattice surgery, compilation
\end{IEEEkeywords}

\begin{figure*}[t]
    \centering
    \includegraphics[width=0.85\linewidth]{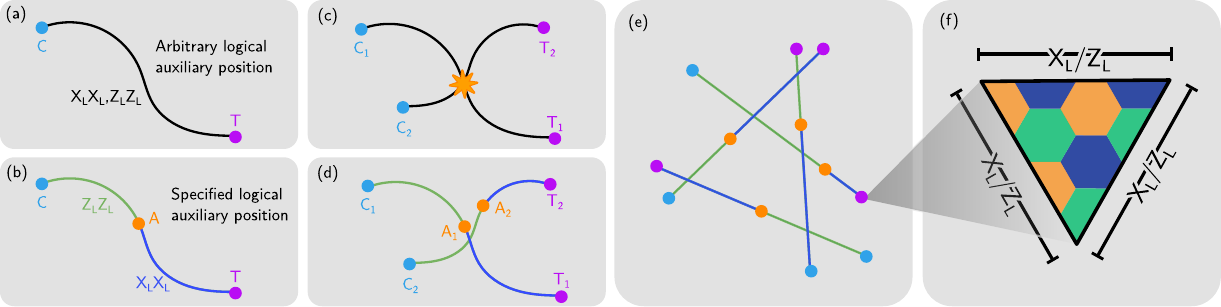}
    \caption{Overview of the coarse-grained and fine-grained routing approaches for 
lattice surgery compilation on the color code. (a)~In the coarse-grained approach,  the $X_LX_L$ and $Z_LZ_L$ measurements of a CNOT gate are treated jointly along a path between control (C) and target (T) qubit, without explicitly specifying the position of the auxiliary qubit (A). The entire path is therefore blocked for the full duration of the gate. (b)~In the fine-grained approach proposed in this work, the $Z_LZ_L$ and $X_LX_L$ path segments are occupied consecutively in time,
with the auxiliary qubit position explicitly fixed at their junction. W.l.o.g. blue path segments are routed first and green segments second, independently of the $X_LX_L$, $Z_LZ_L$ assignment, as their order can be interchanged. (c)~As a consequence, in the coarse-grained picture all crossings between paths are 
treated as conflicts, forcing gates to be scheduled in separate routed layers. 
(d)~In the fine-grained picture, many crossings are harmless since the two 
measurement phases are performed consecutively in time, allowing more gates to 
be executed in parallel and reducing the routed circuit depth. This flexibility 
in auxiliary qubit placement is a feature native to the color code, since it has both $X_L$ and $Z_L$ available per boundary (f). (e) shows a toy example of overlapping CNOT paths that can be executed in parallel. For clarity, paths are depicted in $\mathbb{R}^2$, but in practice they are defined on the hexagonal macroscopic routing graph. Note that the path colors in (a)–(e) are chosen for visual distinction only and are unrelated to the plaquette coloring of the color code in (f).
}
\label{fig:overview}
\end{figure*}

\section{Introduction}

Useful quantum computing will only be possible with quantum error correction in place~\cite{shor1996fault, Shor1995, steane1999efficient, Steane1996, kitaev1997quantum, preskill_beyond_2025}.
For large-scale fault-tolerant quantum computing, it is necessary to define compilation routines that specify how logical computations are executed on hardware. One part of this pipeline is to compile a logical circuit in the Clifford+T gate set onto operations on a 2D architecture, leaving syndrome extraction compilation to a downstream layer.
In the context of 2D nearest-neighbor architectures, such as superconducting hardware with static physical qubits, performing logical computation with topological codes is predominantly done via lattice surgery~\cite{horsman_surface_2012, fowler2019lowoverheadquantumcomputation, landahl_quantum_2014}.
Lattice surgery compilation for topological codes has mostly focused on the surface code~\cite{herr_lattice_2017, herr_optimization_2017, lao_mapping_2018, beverland_surface_2022, zhu_ecmas_2023, watkins_high_2024, silva_multi-qubit_2024, molavi_dependency-aware_2024, robertson_resource_2025, hofmeyr2026puremagicdynamicschedulerlattice, iacobacci2026flowbasedlatticesurgeryoptimization, transpiler_curb, zhu2026o3lsoptimizinglatticesurgery, chamberland2026patchworkautomatedlatticesurgery, zhou2026topolslatticesurgerycompilation, tqec, LSQCA, tornow2026rushhourdynamicallyreconfigurablelatticesurgery}, while the color code remains underrepresented despite initial work~\cite{herzog_lattice_2025, herzog2025exploitingmovablelogicalqubits, herzog2026latticesurgerycompilationcolor, yu2026spacetimelayoutlogicalcompilation}. This is a notable gap, as the color code’s structural advantages over the surface code make it a particularly compelling target for compilation.

In such hardware architectures with physically static qubits, the locations of logical qubits are typically assumed to be fixed throughout the computation. Previous work~\cite{herzog2025exploitingmovablelogicalqubits} challenged this place-and-route paradigm for the color code, showing that movable logical qubits -- realized via teleportation during the lattice surgery CNOT gate -- can reduce routed circuit depth and enable greater parallelism. The underlying mechanism relies on a suitable rewrite of the measurement-based CNOT that enables moving logical qubits for free, which is particularly easy to exploit for the color code.

Despite this potential, current color code compilers~\cite{herzog2025exploitingmovablelogicalqubits, herzog_lattice_2025} do not leverage it in full. As a simplifying assumption, the auxiliary qubit position is left unspecified during routing, meaning that any crossing between two paths describing CNOT gates must be treated as a potential conflict -- an approximation we refer to as \emph{coarse-grained} routing. Consequently, paths that could in principle be scheduled concurrently are unnecessarily serialized.

In this work, we explicitly leverage the flexible auxiliary qubit placement -- an approach we call \emph{fine-grained} routing. For a given path defining the CNOT operation, the auxiliary logical qubit can be placed anywhere along the bulk of the path, allowing crossing paths to often be scheduled in parallel by a suitable choice of auxiliary qubit positions. This flexibility is native to the color code and is not directly available in the surface code, where the differing boundary structure requires the auxiliary qubit to be placed at a specific location or necessitates usage of additional auxiliary space. Enabling fine-grained routing for movable logical qubits first requires solving it in the static case: given a set of crossing paths on the routing graph, one must determine whether valid auxiliary qubit positions exist such that all CNOT gates can be executed in parallel, which we address via new heuristics. With fine-grained static routing in place, the framework extends naturally to movable logical qubits by allowing the auxiliary qubit to be placed outside the path itself, recovering and improving upon movable compilation for color codes~\cite{herzog2025exploitingmovablelogicalqubits}.

\autoref{fig:overview} makes the distinction between the currently available coarse-grained and the fine-grained approach proposed in this work explicit. \autoref{fig:overview}{a} illustrates the ``coarse-grained'' assumption, where the 
$X_LX_L$ and $Z_LZ_L$ measurements defining a CNOT gate are considered jointly along a path between control and target qubit, without explicitly specifying the position of the auxiliary qubit. As a result, the entire path is treated as blocked for the full duration of the CNOT gate. \autoref{fig:overview}{b} shows the fine-grained picture considered in this work: the $Z_LZ_L$ measurement is performed along the green (light) path segment and the $X_LX_L$ measurement along the blue (dark) path segment, with the auxiliary qubit position explicitly specified at their junction. Consequently, in the coarse-grained approach, all path crossings are treated as conflicts, see \autoref{fig:overview}{c}, while in the fine-grained picture, many crossings are harmless, see \autoref{fig:overview}{d}, since the $Z_LZ_L$ and $X_LX_L$ measurements are performed consecutively in time. \autoref{fig:overview}{e} displays a toy example with multiple overlapping paths and valid auxiliary qubit placements. 
This flexibility to choose the auxiliary qubit position is native to the color code, and many -- though not all -- configurations of crossing paths admit a valid auxiliary qubit placement that allows gates to be executed in parallel. %
Evaluations demonstrate relative improvements in routed circuit depth of up to $26.6\%$ over the state-of-the-art, with absolute gains growing for deeper circuits. Notably, fine-grained static routing alone already matches or surpasses coarse-grained movable routing, while adding movable routing in the fine-grained setting yields further gains. An open-source implementation of our method is available as part of the Munich Quantum Toolkit (MQT)~\cite{mqt} at \url{https://github.com/munich-quantum-toolkit/qecc}.

This paper is structured as follows. Background on the color code and lattice surgery is introduced in~\autoref{sec-background}. Subsequently, the fine-grained approach for color code compilation is motivated and the proposed algorithm is introduced. We continue with an evaluation of its performance in~\autoref{sec-performance} and conclude in~\autoref{sec-conc}.

\section{Background \& Related Work}\label{sec-background}

On 2D quantum computing architectures with nearest-neighbor interactions, \textit{topological codes}~\cite{bombin_topological_2006, Bombin_introduction_2013, bombin_topological_2010} are a prominent class of error-correcting codes, as they provide stabilizers~\cite{gottesman1997stabilizercodesquantumerror} as local objects on the architecture.
The most prominent example of a topological code is the \textit{surface code}~\cite{fowler_surface_2012, Kitaev_2003, Dennis_2002}. 
However, the \textit{color code}~\cite{bombin_topological_2006, kubica_abc_2018} offers a promising alternative to the surface code as it can perform single qubit Clifford gates transversally and has more flexible logical operators.
The major downside of the color code is its more challenging decoding task -- however, recent research shows increasing performance~\cite{koutsioumpas2026_gpu, koutsioumpas_colour_2025} and below-threshold performance in experiments~\cite{lavasani2026quantumerrorcorrectioncolor}. 

\begin{example}
    \autoref{fig:overview}{f} displays an example of the color code with distance $d=5$, i.e., it can correct $t=(d-1)/2 = 2$ errors. Generally, color codes are defined on a three-valent and three-colorable lattice with the $6.6.6$ lattice considered here. Each vertex contains a physical data qubit and each plaquette defines both an $X$ and a $Z$ stabilizer, i.e., the code is self-dual. Representatives of the logical $X_L$ and $Z_L$ operators can be found along each side of the patch. 
\end{example}

\begin{figure}[b]
    \centering
    \includegraphics[width=\linewidth]{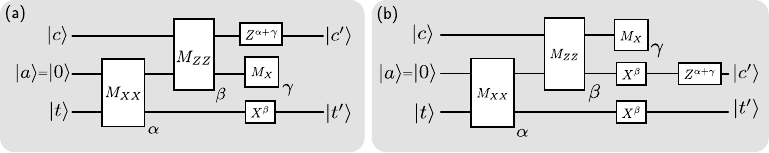}
    \caption{Measurement-based schemes for the CNOT gate, with $\ket{c}$ the control qubit, $\ket{t}$ the target qubit and $\ket{a}$ the auxiliary qubit. (a) Standard scheme. (b) CNOT + teleportation where the control qubit is moved from its initial position to the auxiliary qubit's position~\cite{herzog2025exploitingmovablelogicalqubits}.}
    \label{fig:meas-based}
\end{figure}

\textit{Lattice surgery}~\cite{Bombin_2009_deformation, horsman_surface_2012, landahl_quantum_2014} is the dominant method to perform logical multi-qubit gates with topological codes. Given a logical circuit in the Clifford+T gate set, lattice surgery is particularly necessary to perform the CNOT gate, which is decomposed via a measurement-based scheme for that purpose. A representative scheme is shown in \autoref{fig:meas-based}{a}. Note that the temporal order of the $X_LX_L$ and $Z_LZ_L$ can also be switched~\cite{landahl_quantum_2014}. Instead of keeping the control and target qubit at their initial positions, one can, for instance, teleport the control qubit to the location of the auxiliary qubit as shown in \autoref{fig:meas-based}{b}. If the temporal order of the $X_LX_L$ and $Z_LZ_L$ measurements is exchanged, one teleports the target qubit to the auxiliary qubit's position instead.

Note that the structure of the color code is particularly flexible for lattice surgery: If two patches are placed on a 2D architecture, an $X_LX_L$ or $Z_LZ_L$ measurement can be performed between any pairs of boundaries of the two patches. In the surface code, however, the logical operators $X_L$ and $Z_L$ are perpendicular to each other which restricts the options of performing lattice surgery between the patches, as will be illustrated in \autoref{sec-main}.

The predominant body of lattice surgery compilation literature focuses on the surface code~\cite{herr_lattice_2017, herr_optimization_2017, lao_mapping_2018, beverland_surface_2022, zhu_ecmas_2023, watkins_high_2024, silva_multi-qubit_2024, molavi_dependency-aware_2024, robertson_resource_2025, hofmeyr2026puremagicdynamicschedulerlattice, iacobacci2026flowbasedlatticesurgeryoptimization, transpiler_curb, zhu2026o3lsoptimizinglatticesurgery, chamberland2026patchworkautomatedlatticesurgery, zhou2026topolslatticesurgerycompilation, tqec, wang2026demanddrivenroutingspacelatticesurgery, kim2026spiderlsleveragingzxreduction}. These works span different compilation paradigms, including Clifford$+T$ and multi-qubit Pauli measurement-based approaches, where neither has been shown to be generally superior towards the other~\cite{leblond2025quantumresourcecomparisonleading}, as well as pipe-diagram-based spacetime compilation~\cite{iacobacci2026flowbasedlatticesurgeryoptimization, zhou2026topolslatticesurgerycompilation, kim2026spiderlsleveragingzxreduction}. Movement of logical data patches for compilation purposes has been explored in~\cite{LSQCA, tornow2026rushhourdynamicallyreconfigurablelatticesurgery, wang_optimizing_2024}, though with a focus on dense layouts with surface codes rather than sparse layouts with color codes as considered here.

Lattice surgery compilation for color codes remains comparatively underexplored, despite the color code's favourable properties. A pipe-diagram-based approach for the color code has been developed in~\cite{herzog2026latticesurgerycompilationcolor, yu2026spacetimelayoutlogicalcompilation}. The Clifford+T routing framework of~\cite{herzog_lattice_2025}, extended with movable logical qubits in~\cite{herzog2025exploitingmovablelogicalqubits}, forms the direct basis of the present work. Both references adopt a coarse-grained approximation in which the auxiliary qubit position is left unspecified; here we make this choice explicit, unlocking a color-code-native flexibility that reduces routed circuit depth in both the static and movable setting.

\section{Proposed Approach}~\label{sec-main}
Lattice surgery compilation can be formalized by defining a \textit{routing graph} $\mathcal{R} = (V_{\mathcal{R}},E_{\mathcal{R}})$ where each vertex in $V_{\mathcal{R}}$ specifies a topological code patch, here the triangular patches of the color code. They can either be logical data qubits, logical auxiliary qubits or auxiliary patches for lattice surgery~\cite{herzog2025exploitingmovablelogicalqubits, herzog_lattice_2025}. A CNOT gate is represented by a \textit{path} on that graph, connecting control and target logical qubits as a subset of vertices. In the fine-grained picture proposed here, a path is split in two \textit{path segments} that represent either the $X_LX_L$ or $Z_LZ_L$ measurement by the vertex representing logical auxiliary qubit. This section illustrates the idea and provides how the fine-grained approach is implemented.
\subsection{Motivating Examples}
The following provides an explicit example that shows the benefit of the fine-grained picture on the hexagonal routing graph for the color code.
\begin{figure}
    \centering
    \includegraphics[width=0.5\linewidth]{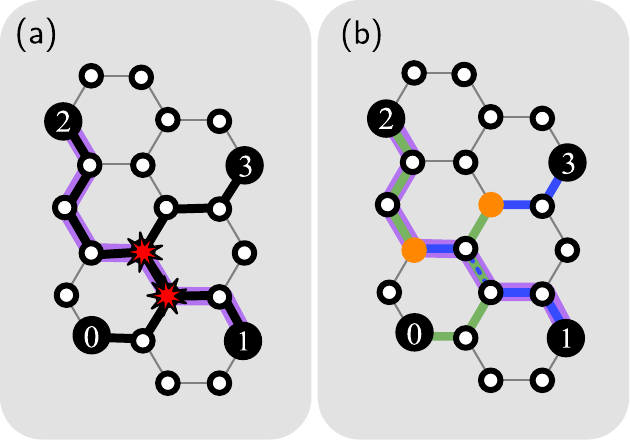}
    \caption{Example on the hexagonal routing graph for a circuit with CNOT(1,2) [violet shading] and CNOT(0,3) [no shading]. (a) Simplified assumption from current color code compilers assuming a conflict if two paths overlap. (b) Specific choice of logical auxiliary position allows to route both gates without conflicts. Only path segments of different color overlap (indicated by dashed line) such that no timing conflicts arise. Colors are formally defined on vertices but drawn on edges for visual clarity. Finally, note that both $\mathcal{R}$ on the logical level and the color code's physical lattice are hexagonal.}
    \label{fig:example_fg_vs_cs}
\end{figure}

\begin{example}
    While \autoref{fig:overview}{c} and \autoref{fig:overview}{d} show an abstract example comparing ``coarse-grained'' and ``fine-grained'' routing in $\mathbb{R}^2$, \autoref{fig:example_fg_vs_cs} explicitly shows an instantiation on the hexagonal routing graph $\mathcal{R}$. Black nodes represent logical data qubits, white nodes represent auxiliary patches, and the yellow node marks the chosen logical auxiliary qubit position. In \autoref{fig:example_fg_vs_cs}{b}, blue (dark) and green (light) path segments indicate the two consecutive measurement operations (w.l.o.g. blue first, green second). For CNOT(1,2), the blue segment represents $Z_LZ_L$ and the green segment represents $X_LX_L$. Path segments can be assigned in an analogous manner for CNOT(0,3). This example shows that conflicts present in the coarse-grained picture (\autoref{fig:example_fg_vs_cs}{a}) of~\cite{herzog2025exploitingmovablelogicalqubits} can be resolved by explicitly specifying the auxiliary qubit positions (\autoref{fig:example_fg_vs_cs}{b}).
\end{example}
This raises the question of why such flexibility in auxiliary qubit placement is specific to the color code -- which is illustrated next.
\begin{figure}
    \centering
    \includegraphics[width=0.5\linewidth]{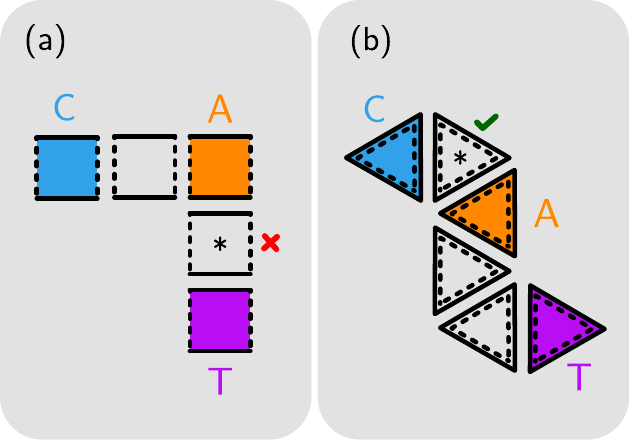}
    \caption{Possible logical auxiliary qubit locations along a given path for a CNOT gate with lattice surgery steps as in \autoref{fig:meas-based}. Solid black lines indicate the availability of an $X_L$ operator along that boundary, while dotted black lines indicate the availability of a $Z_L$ operator. (a) Due to limited logical operator availability, the logical auxiliary qubit has to be placed in the corner. Any other position cannot work. (b) Color code patches have both $X_L$ and $Z_L$ available per boundary. Thus, for a given CNOT path one can flexibly choose a location of the logical auxiliary qubit.}
    \label{fig:example_cc_vs_sc}
\end{figure}

\begin{example}
    \autoref{fig:example_cc_vs_sc} illustrates the difference in auxiliary qubit placement flexibility between the surface code and the color code for a given CNOT path following \autoref{fig:meas-based}{a}. In the surface code~(\autoref{fig:example_cc_vs_sc}{a}), the auxiliary qubit must be placed at the specific location marked in yellow~(A), since only there can lattice surgery be performed between the dotted ($Z_LZ_L$) boundary of~(C) and~(A) as well as between the solid ($X_LX_L$) boundary of~(A) and~(T). Any other position along the path, such as the one marked by an asterisk, is invalid because here the required $Z_LZ_L$ measurement cannot be performed with this patch. Changing the auxiliary qubit position would require altering the path itself. In contrast, on the color code~(\autoref{fig:example_cc_vs_sc}{b}), both $X_L$ and $Z_L$ operators are available at every boundary, so the logical auxiliary qubit can be placed flexibly anywhere along the path. For example, both the yellow position~(A) and the alternative location marked by an asterisk are valid choices.
\end{example}

These examples demonstrate that the color code offers native flexibility in auxiliary qubit placement that is unavailable in the surface code, and that previous work on color codes left unleveraged. In the following, we show how making this choice explicit leads to a more powerful routing scheme.

\subsection{Problem Formulation}
\begin{figure}[t]
    \centering
    \includegraphics[width=0.35\linewidth]{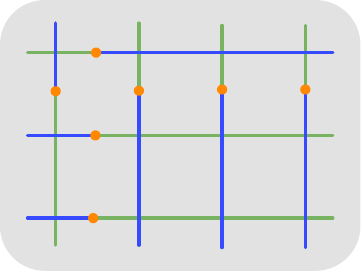}
    \caption{Grid shaped arrangement of paths $S_1,...,S_7$. Valid locations of the auxiliary qubits are shown in yellow with the respective coloring of path segments. One could extend this structure for general $n$ and a valid $\{a_i\}_{i=1}^n$ and $\{c_i^0\}_{i=1}^n$ always exists. For simplicity the toy example is drawn in $\mathbb{R}^2$.}
    \label{fig:grid_example}
\end{figure}
Prior work~\cite{herzog2025exploitingmovablelogicalqubits} proposed a \textit{Sliding Window Approach with Simulated Annealing} to find suitable positions to move logical data patches. The present work denotes this as \textit{movable routing}. This algorithm used a \textit{shortest-first routing subroutine}, which we call \textit{static routing}. 
We develop a fine-grained static routing algorithm in \autoref{sec-main-static}, and show how it enables a fine-grained movable routing scheme in \autoref{sec-main-movable}.

Routing CNOT gates in a fine-grained manner requires to find paths, auxiliary qubit positions, thereby also path segments that correspond to the $X_LX_L$ and $Z_LZ_L$ part of the computation as well as the routing order. %
Considering the measurement-based scheme illustrated in \autoref{fig:meas-based}{a}, the path segment between target and auxiliary qubit is routed first ($X_LX_L$) and the line segment ranging from the auxiliary qubit to the control qubit is routed second ($Z_LZ_L$). Note that the order can also be flipped~\cite{landahl_quantum_2014}. This means that while paths are allowed to overlap, path segments whose lattice surgery operations are executed in parallel are not allowed to overlap.

More formally, let $S_1,\dots,S_n$ be paths on the routing graph $\mathcal{R}$, each given as a list of vertices in $V_\mathcal{R}$, where pairs of paths are allowed to intersect, i.e., share vertices, but no vertex lies on more than two paths. For each path $S_i$, choose an interior vertex $a_i$ (the logical auxiliary qubit) that is not an intersection vertex and splits $S_i$ into two path segments. W.l.o.g., let $S_i^0$ denote the path segment connecting $a_i$ to the control vertex and $S_i^1$ the path segment connecting $a_i$ to the target vertex; these are fully determined once $a_i$ is chosen. Assign a color $c_i^0 \in \{0,1\}$ to $S_i^0$, and set $c_i^1 = 1 - c_i^0$ for $S_i^1$.\footnote{By this setting, $a_i$ is always assigned both colors, which is in accordance with the requirement that $a_i$ is not allowed to be an intersection vertex.} A choice of $\{a_i\}_{i=1}^n$ and $\{c_i^0\}_{i=1}^n$ is \textit{valid} if 
\begin{equation*}
    \bigcap\limits_{\{(i, m ) \ : \ c_i^m = k\}} S_i^{m}  = \emptyset \ \ \  \forall k \in \{0, 1\}
\end{equation*}
that is, all path segments with the same color are vertex disjoint.

Note that the coarse-grained setting is a special case of this formulation: if the paths are vertex-disjoint, there are no intersections to resolve, so any choice of auxiliary positions is valid. Finding a valid solution in the coarse-grained method is therefore trivial, and every set of paths accepted by~\cite{herzog2025exploitingmovablelogicalqubits} is also valid here.%

Routing large sets of overlapping paths simultaneously is desirable, since the more gates that can be executed in the same layer, the lower the routed circuit depth (and spacetime volume), and thus the faster the execution. For special configurations, such as the grid-like crossing pattern illustrated in Fig.~\ref{fig:grid_example}, a valid choice of $\{a_i\}_i$ and $\{c_i^0\}_i$ exists no matter how many paths are added. In general, however, the solution is not obvious: the paths arising during routing are typically irregular, so valid solutions cannot be expected for arbitrary sets of paths.

\subsection{Leveraging Flexible Auxiliary Positions in Static Routing}\label{sec-main-static}

In the static routing of~\cite{herzog_lattice_2025, herzog2025exploitingmovablelogicalqubits}, all paths within a routed layer are required to be vertex-disjoint, i.e., $S_i\cap S_j=\emptyset$ for $i\neq j$. The CNOT gates of one logical layer\footnote{A logical layer is a set of logical gates that can be executed in parallel in principle as they act on a disjoint set of qubits.}, are ordered by the length of their shortest path on the routing graph. The shortest of these paths is routed first, and the remaining gates are added successively via Dijkstra's algorithm, where each new path possibly has to route around the paths that are already placed to remain vertex-disjoint. If no path can be found for a gate anymore, it is pushed into the next logical layer. The procedure is then repeated for the next layer.

To enable leveraging the explicit placement of auxiliary qubits, the strict requirement of vertex-disjoint paths is loosened towards allowing overlaps between paths but requiring vertex-disjointness for path segments that are executed in parallel\footnote{For the surface code, a similar loosening of the vertex-disjointness is used in~\cite{beverland_surface_2022}, where edge-disjoint instead of vertex-disjoint paths are required. On a rectangular grid, paths can share a vertex but remain edge-disjoint. This relaxation is not available on the hexagonal routing graph, where every vertex has degree three: two paths that pass through a common vertex necessarily share an edge.}, i.e., if they have the same colors. 

\begin{figure}[t]
    \centering
    \includegraphics[width=0.8\linewidth]{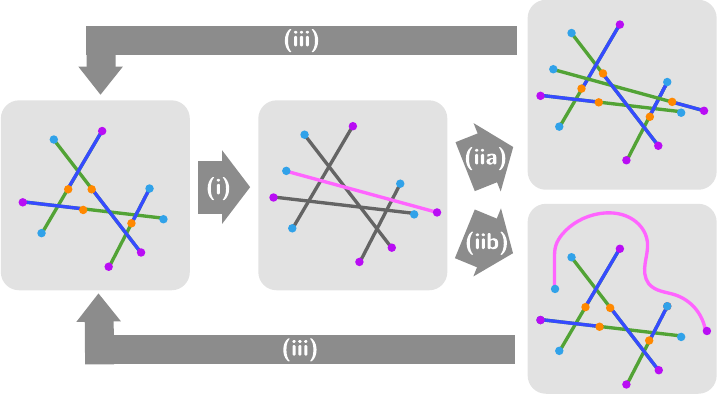}
    \caption{Overview of fine-grained static routing within a given logical layer. Starting with an intermediate solution, another CNOT gate is supposed to be added in step (i), indicated in pink. While adding a new path that overlaps with the previous found paths, the previous solution might not be compatible with the solution on the new path, therefore the auxiliary positions and the coloring are searched again. In the given toy example, the solution can be found via brute-force search (iia). However, if no solution can be found (iib); it will require to route around the previous solution. There is another possibility not shown in the figure for simplicity: If not even a route around can be found, the new gate has to be pushed into the next layer (iic). If there are further gates in the current logical layer, both in case (iia) and (iib), we start again in the beginning (iii) and repeat the procedure until no gates are left in the current logical layer or case (iic) happens. }
    \label{fig:alg-fg}
\end{figure}

The overview of the fine-grained static routing is shown in \autoref{fig:alg-fg}, which illustrates how paths are added subsequently. For the intermediate solution at the beginning, valid $\{a_i\}_i$ and $\{c_i^0\}_i$ have been found already in a previous iteration. Note that shortest paths are routed first as explained above. While adding another gate, whose shortest path overlaps with the current intermediate solution (i), the original solution might not be compatible with the new choice. Therefore, the auxiliary position and the coloring need to be fully searched again (iia). If no valid solution exists, we use an alternative path, without overlaps with the paths of the intermediate solution (iib), instead. The procedure is repeated until no CNOT gates are left in the current logical layer or if no alternative path (iic) could be found.

Each time, step (ii) is performed, the $\{a_i\}_i$ and $\{c_i^0\}_i$ are searched in a brute-force manner. That is, one enumerates the auxiliary positions and the coloring for each path segment until a valid solution is found. To reduce the search space, we group the vertices along each path into \textit{regions}: the sets of vertices between two successive intersection vertices (or between an endpoint of a path and the nearest intersection vertex). All vertices within a region are equivalent as auxiliary qubit candidates, so it suffices to test one representative per region rather than every vertex. %
Using the brute-force search, the computational cost grows exponentially with the number of overlapping paths $n$. Therefore, we add a parameter \emph{MaxCapacity} as the threshold value for $n$ to avoid the computational blow-up. The relation between the \emph{MaxCapacity} and the routed depth will be detailed in \autoref{sec-performance}.

\subsection{Extension to Movable Routing}\label{sec-main-movable}
\begin{figure}
    \centering
    \includegraphics[width=0.6\linewidth]{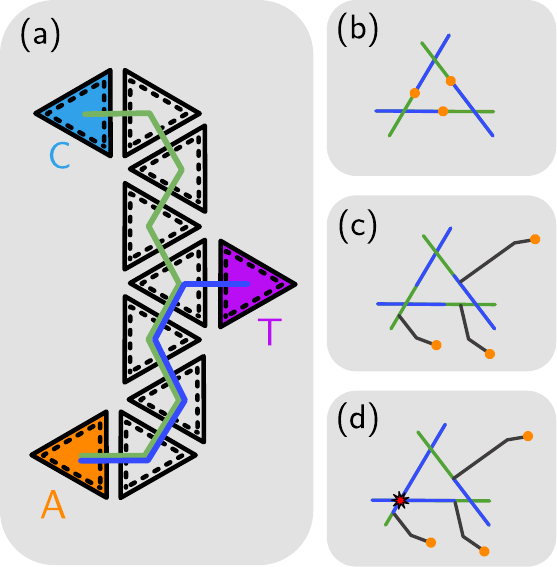}
    \caption{
    Trees for movable logical qubits. (a) One can start with~\autoref{fig:example_cc_vs_sc}{b} and extend the location of the auxiliary qubit beyond the shortest path between control and target qubit. Extending the path to a tree allows higher degrees of freedom for moving a logical data qubit to the auxiliary qubit location as shown in \autoref{fig:meas-based}{b}. (b,c,d). Given a set of overlapping paths and valid placement of auxiliary qubits (b), adding tree extensions (black) has to follow certain rules. Arbitrarily adding extensions (c) can lead to conflicts (d). Instead, the extension should start from the same region as the original auxiliary qubit in (b). 
    }
    
    \label{fig:stein-ext}
\end{figure}

While for coarse-grained movable routing, finding extensions to \textit{trees} was straightforward as no overlaps between paths were allowed. However, certain rules must apply in the fine-grained case. The following example introduces the notion of a \textit{tree} and illustrates these additional rules.
\begin{example}
    Considering the path from \autoref{fig:example_cc_vs_sc}{b}, one can extend it to a \textit{tree} in order to have more flexibility in moving logical qubits to different locations on the lattice. An example tree extension can be seen in \autoref{fig:stein-ext}{a}, where the logical auxiliary qubit is placed at the end of the extension. Following \autoref{fig:meas-based}{b}, one can measure $X_LX_L$ first (blue) and $Z_LZ_L$ second (green) along the indicated paths and automatically teleport the control to the auxiliary qubit location. 

    Given a set of overlapping paths with valid placement of auxiliary logical qubits (\autoref{fig:stein-ext}{b}), one may be tempted to arbitrarily add tree extensions (\autoref{fig:stein-ext}{c}), indicated in black as the tree extension contains both a blue and green path segment. Adding tree extensions requires to re-allocate the logical auxiliary qubit. While this works for two of the shown extensions, one extension is invalid (\autoref{fig:stein-ext}{d}) -- as shown by the red star -- because between the original logical auxiliary location and the new location, there is a crossing of two paths. This auxiliary qubit placement is not possible since it leads to a path crossing where both path segments have the same color, which is a conflict. 
\end{example}

More specifically this means, the options for tree initialization for the simulated annealing procedure~\cite{herzog2025exploitingmovablelogicalqubits} become more limited because the
extension must be compatible with the original fine-grained path. Namely, if the
branching point is not placed within the \textit{region} of the path where the auxiliary qubit is placed already, conflicts appear. Second, if the fine-grained method is used, one can no longer freely choose between teleporting from target to auxiliary qubit or from control to auxiliary qubit as this is already fixed by the temporal ordering of $X_LX_L$ and $Z_LZ_L$ measurements.
More specifically, we teleport control (target) qubit if we routed from target (control) to ancilla first, as the circuit shown in \autoref{fig:meas-based}{b}. Incorporating these constraints enables leveraging the flexibility in auxiliary qubit placement to substantially improve the movable routing of~\cite{herzog2025exploitingmovablelogicalqubits}.

\newsavebox{\plotbox}
\begin{figure}[t]
  \begin{subfigure}[c]{0.35\linewidth}
    \centering
    \includegraphics[width=\linewidth]{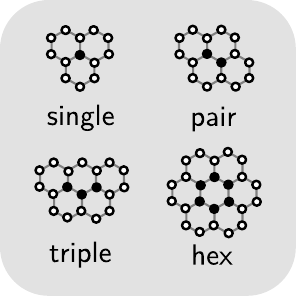}
    \caption{}
    \label{fig:layouts}
  \end{subfigure}
  \hfill
  \begin{subfigure}[c]{0.62\linewidth}
    \centering
    \includegraphics[width=\linewidth]{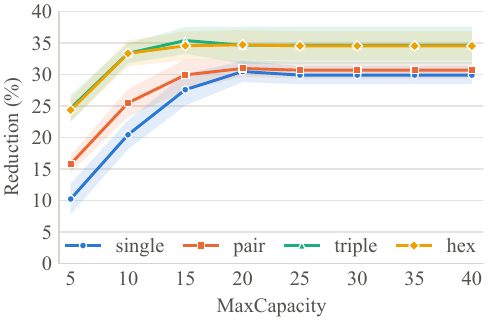}
    \caption{}
    \label{fig:max-cap-sat}
  \end{subfigure}

  \caption{(a)~The four layouts considered in the evaluation with different layout
  densities: $c_{\mathrm{single}}=1/8$, $c_\mathrm{pair}=1/4$,
  $c_\mathrm{triple}=3/10$ and $c_\mathrm{hex}=3/7$. $c$ is the asymptotic ratio
  between the number of data patches and the total number of patches.
  (b)~Reduction of the fine-grained routing compared to the coarse-grained routing
  $1 - \tilde{d}_{\mathrm{fg,st}}/\tilde{d}_{\mathrm{cg,st}}$ under different \textit{MaxCapacity} in the static
  case. The number of logical data qubits is set as $q = 432$ with 2560 CNOT gates
  ($g = 40, \ d_L = 64$). 10 circuits were sampled per data point, and the shaded
  area corresponds to the sample standard deviation.}
  \label{fig:layouts-and-maxcap}
\end{figure}

{
\begin{figure*}[t]
  \renewcommand{\thesubfigure}{\roman{subfigure}}
  \centering
  \begin{subfigure}[c]{0.5\linewidth}
    \vspace{0pt}
    \centering
    \includegraphics[width=\linewidth]{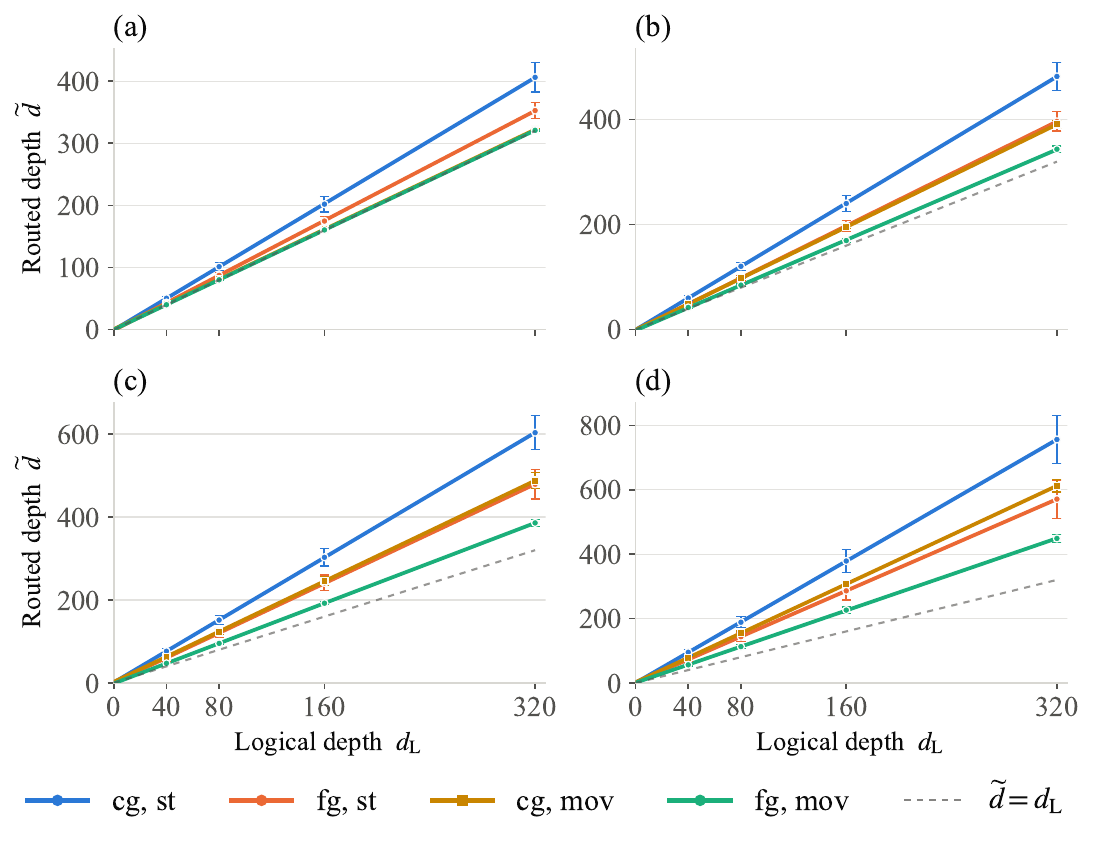}
    \caption{}
    \label{fig:depth-fit}
  \end{subfigure}%
  \hfill
  \begin{minipage}[c]{0.41\linewidth}
    \vspace{0pt}
    \begin{subfigure}[t]{\linewidth}
      \centering
      \small
      \setlength{\tabcolsep}{5pt}
      \renewcommand{\arraystretch}{1.5}
      \begin{tabular}{|l|c|c|c|c|}
        \hline
        & $a_{\mathrm{cg,st}}$ & $a_{\mathrm{cg,mov}}$ 
        & $a_{\mathrm{fg,st}}$ & $a_{\mathrm{fg,mov}}$ \\
        \hline
        single & 1.27 & 1.00 & 1.10 & 1.00 \\
        pair   & 1.50 & 1.22 & 1.24 & 1.08 \\
        triple & 1.88 & 1.52 & 1.50 & 1.21 \\
        hex    & 2.36 & 1.91 & 1.78 & 1.40 \\
        \hline
      \end{tabular}
      \caption{}
      \label{tab:fit-values}
    \end{subfigure}

    \vspace{1.5em}

    \begin{subfigure}[t]{\linewidth}
      \centering
      \small
      \setlength{\tabcolsep}{5pt}
      \renewcommand{\arraystretch}{1.5}
      \begin{tabular}{|l|c|c|c|}
        \hline
        & $r_{\mathrm{cg,st}}^{\mathrm{fg,st}}$ 
        & $r_{\mathrm{cg,mov}}^{\mathrm{fg,mov}}$ 
        & $r_{\mathrm{fg,st}}^{\mathrm{fg,mov}}$ \\
        \hline
        single & 13.0 $\pm$ 4.2 &  0.4 $\pm$ 0.6 &  8.9 $\pm$ 3.4 \\
        pair   & 17.6 $\pm$ 4.1 & 12.1 $\pm$ 2.5  & 13.2 $\pm$ 3.9 \\
        triple & 20.3 $\pm$ 6.9& 20.8 $\pm$ 2.6  & 19.1 $\pm$ 5.2\\
        hex    & 24.4 $\pm$ 5.0& 26.6 $\pm$ 2.1  & 20.7 $\pm$ 7.3\\
        \hline
      \end{tabular}
      \caption{}
      \label{tab:rel-improvements}
    \end{subfigure}
  \end{minipage}

  \caption{Performance evaluation results for $g=8$ and $MaxCapacity=8$. ``cg'' stands for coarse-grained and ``fg'' for fine-grained. ``st'' denotes the static routing while ``mov'' denotes the movable routing. (i) Number of routed layers $\tilde{d}$ for $\tilde{d}_{\mathrm{cg,st}}$, $\tilde{d}_{\mathrm{cg,mov}}$ (with method from~\cite{herzog2025exploitingmovablelogicalqubits}) as well as $\tilde{d}_{\mathrm{fg,st}}$, $\tilde{d}_{\mathrm{fg,mov}}$ (present work) for (a) single (b) pair (c) triple and (d) hex layout. 10 circuits were sampled per data point. Error bars display the sample standard deviation. 
  (ii) Slopes $a$ from linear fits $\tilde{d} \approx a \cdot d_L + t$ to the mean values, for each routing method and layout ($t$ omitted as it captures a constant offset with no bearing on the scaling behavior).
  (iii)~Mean relative routed depth improvements $r_\mathrm{B}^{\mathrm{A}} = 1 - \tilde{d}_{\mathrm{A}}/\tilde{d}_{\mathrm{B}}$ with sample standard deviations %
   (\%) between routing methods at $d_L = 320$.}
  \label{fig:results}
\end{figure*}
}
\balance
\section{Performance Evaluation}~\label{sec-performance}
The proposed fine-grained routing has been implemented within the MQT~\cite{mqt} (at \url{https://github.com/munich-quantum-toolkit/qecc}), which also provides the coarse-grained compiler of~\cite{herzog2025exploitingmovablelogicalqubits} the present work builds upon. We evaluate the proposed fine-grained routing, in the static and movable case, on randomly sampled CNOT circuits. The circuits are parameterized by the number of logical data qubits $q$, the logical depth $d_L$, and the number of CNOT gates per logical layer $g$, yielding a total of $G = g \cdot d_L$ gates per circuit. The parameter $g$ controls the circuit density, which together with the layout density $c$ -- the asymptotic ratio of data patches to total patches on the routing graph, as seen in \autoref{fig:layouts-and-maxcap}{a} -- determines how much parallelism is available and how congested the routing graph becomes. In turn, this influences the final routed depth $\tilde{d}$ of the compilation.

First, we motivate why a fixed cutoff value \textit{MaxCapacity} is sufficient. In the static (st) setup, we compare the routed depths of the fine-grained (fg) and coarse-grained (cg) routing and report the reduction $1 - \tilde{d}_{\mathrm{fg,st}}/\tilde{d}_{\mathrm{cg,st}}$ for $q = 432, \ d_L = 64, \  g = 40$ in~\autoref{fig:layouts-and-maxcap}{b}. The reduction saturates with increasing \textit{MaxCapacity}, confirming that fixing this value is reasonable without sacrificing solution quality.

\autoref{fig:results} displays the improvements the fine-grained routing offers across all four layouts (\autoref{fig:layouts-and-maxcap}{a}). In \autoref{fig:results}{i}, the static fine-grained routing already performs comparably to the coarse-grained movable (mov) routing, even surpassing it particularly in the ``hex'' layout -- highlighting that making the auxiliary qubit placement explicit in the static case alone recovers a substantial portion of the gain previously attributed to qubit movement. Going beyond the static case, the fine-grained movable routing consistently outperforms all other routing methods. This is confirmed quantitatively by the slopes $a$ in \autoref{fig:results}{ii}: $a_{\mathrm{fg,mov}}$ is the lowest across all layouts, with the ``single'' layout as the only exception, where $a_{\mathrm{cg,mov}} = a_{\mathrm{fg,mov}}$; as the coarse-grained movable routing already approaches the optimum $\tilde{d} \approx d_L$ there. Since $\tilde{d}$ grows linearly with $d_L$, lower slopes imply that the absolute depth reduction of fine-grained movable routing over competing methods grows with increasing $d_L$, making the proposed approach increasingly beneficial for deeper circuits.

The relative improvements in \autoref{fig:results}{iii} further confirm that gains increase with layout density, since more congested layouts offer more opportunities for fine-grained conflict resolution. Taken together, three conclusions emerge: fine-graining yields significant depth reductions already in the static case ($r_\mathrm{cg,st}^{\mathrm{fg,st}}$); it provides further clear improvements in the movable setting ($r_\mathrm{cg,mov}^{\mathrm{fg,mov}}$), with up to $26.6\%$ reduction; and despite these gains due to fine-graining, qubit movement itself remains crucial, as evidenced by $r_\mathrm{fg,st}^{\mathrm{fg,mov}}$.

\section{Conclusion}~\label{sec-conc}
We improved lattice surgery compilation for the color code by leveraging the flexibility to freely place the logical auxiliary in a CNOT path, a flexibility that the color code offers but the surface code does not to that extent. This reduces the routed circuit depth compared to~\cite{herzog2025exploitingmovablelogicalqubits} for both static and movable routing. As this work builds on proof-of-principle results, future work should evaluate on real Clifford$+T$ circuits and explore color-code-native lattice surgery schemes that measure multiple commuting logical operators in parallel~\cite{thomsen_low-overhead_2024} for logical compilation. Overall, this work contributes to closing the gap in lattice surgery compilation for the color code.

\section*{Acknowledgement}
\small
L.S.H. thanks Erik Weilandt and Ludwig Schmid for helpful discussions and feedback on the project and manuscript. We acknowledge funding from the European Research Council (ERC) under the European Union’s Horizon 2020 research and innovation program (grant agreement No. 101001318) and Millenion (grant agreement No. 101114305). This work was part of the Munich Quantum Valley, which is supported by the Bavarian state government with funds from the Hightech Agenda Bayern Plus. This work was funded by the Deutsche Forschungsgemeinschaft (DFG, German Research Foundation, No. 563402549). Furthermore, this work was supported by the BMFTR under grant number 13N17298 (SYNQ).
\clearpage
\printbibliography

\end{document}